# Electrical and optical properties of hydrothermally-reduced graphene oxide

Radovan Kukobat,[1*] Zoran P. Popović,[2] Darko Bodroža,[1,3] Sunčica Sukur,[4] Václav Ranc,[4,5] Dragana Stević,[6] Francesco Fumagalli,[7] Pero Sailović,[1,3] Fernando Vallejos-Burgos,[8] Maximilian Krack[9]

[1]University of Banja Luka, Faculty of Technology, Department of Chemical Engineering and Technology, B.V Stepe Stepanovica 73, Banja Luka, Bosnia and Herzegovina

[2]Faculty of Physics, University of Belgrade, Studentski trg 16, 11000 Beograd, Srbija

[3]University of Banja Luka, Faculty of Natural Sciences and Mathematics, Mladena Stojanovića 2, 78000 Banja Luka, Bosnia and Herzegovina

[4]Institute of Molecular and Translational Medicine, Faculty of Medicine and Dentistry, Palacký University and University Hospital Olomouc. 779 00 Olomouc, Czech Republic

[5]Regional Centre of Advanced Technologies and Materials, Czech Advanced Technology and Research Institute, Palacký University Olomouc, 779 00 Olomouc, Czech Republic

[6]University of Novi Sad, Faculty of Technology Novi Sad, Boulevard cara Lazara 1, Novi Sad, Serbia

[7]European Commission, Joint Research Centre (JRC), Ispra, Italy

[8]Morgan Advanced Materials, 310 Innovation Blvd., Suite 250, State College, PA, 16803, United States

[9]Hasselt University and imec, institute for Materials Research (IUMAT), Wetenschapspark 1, 3590 Diepenbeek, Belgium

*Corresponding author's e-mail address: radovan.kukobat@tf.unibl.org

# Abstract

Reducing graphene oxide (GO) without toxic chemicals is a goal for sustainable production of conductive carbon materials. We report a comparative study of hydrothermal reduction of GO in water and aqueous ammonia solution (GO-$NH_4OH$). Reduction was examined at temperatures of 25 – 200 °C, yielding reduced GO with O/C ratios of 0.14 in water and 0.13 in aqueous ammonia. Electrical resistivities of GO reached 0.14 Ω·m in water and 0.11 Ω·m in aqueous ammonia, while optical band gaps were 1.60 eV in water and 0.64 eV in aqueous ammonia. Both water and aqueous ammonia effectively reduce GO, whereas ammonia dopes GO forming pyrrolic nitrogen at 1.20 ± 0.23 at.% at 200 °C through nucleophilic attack. Hydrothermal reduction of GO with aqueous ammonia and water is important for understanding and developing electrically conducting graphene-based materials.

# 1. Introduction

Environmentally friendly reduction of graphene oxides (GO) and improving its electrical resistivity is an important challenge for achieving highly functional materials.[1] GO has electrical resistivity as high as $10^6$ $\Omega$ m,[2] because the free electrons cannot contribute to conduction due to bond formation with functional groups such as carboxyl, hydroxyl, and epoxy. These functional groups are located on the edges of graphene layers and on the basal planes at the edges of defects.[3] Some hole defects in graphene are often called nanowindows[4] due to their unique function which differs from pores because of the single carbon atom thickness. Nanowindows or defects form spontaneously during the oxidation of graphite using the modified Hummers’ method.[5] During the exfoliation of graphite, the $sp^2$ carbons are oxidized forming $sp^3$ carbons that attach the functional groups.[6] The $sp^3$ carbons are undesirable for conducting material fabrication because their $p_z$ electrons are bound to the functional groups, limiting the $sp^3$ carbon atoms to participate in electronic transport. Reduction of oxygen functional groups with $sp^3$ carbon atoms to $sp^2$ carbon atoms, and recovery of the hexagonal crystal lattice is one of the challenges in production of conducting materials.[7] Successful reduction of GO is the key challenge in the fabrication of graphene-based conducting materials. Highly conducting graphene-like materials are necessary for transparent electronics, sensors, and various electronic devices.[8] Thus, many attempts to reduce GO have been made to produce high performance electronic materials.

Reduction of GO is a comprehensive process that includes dry and wet techniques.[9] Dry techniques for reducing GO include thermal reduction at 350 °C under atmospheric pressure.[10] Annealing GO at temperatures above 1000 °C in an inert atmosphere can produce crystalline rGO with low electrical resistivity.[11] Reduction of GO in $N_2$ gas at 600 °C gives the electrical resistivity as low as 0.08 $\Omega$ cm.[12] Wet techniques such as reduction with hydrazine, HI, or $NaBH_4$ in colloidal dispersion, have also been successfully employed.[13,14] Reduction of GO has been conducted in both powder and thin film forms. The diffusion of reducing molecules into graphene layers occurs slowly, as most molecules interact only with the surface. Hydrothermal reduction of GO has been conducted using hydrazine at temperatures of 160 and 200 °C, giving aggregated GO layers.[15] Hydrothermal reduction with NaOH has been performed at 180 °C for 30 min in an autoclave.[16] The mechanism of hydrothermal reduction involves ring opening of epoxy groups to form hydroxyl groups, followed by $H^+$ dehydration during thermal treatment.[17,18] Hydrothermal reduction of GO at 180 °C under $N_2$ or $H_2$ gas yields a high C/O ratio.[19] Recent studies on GO reduction in an autoclave under high pressure of 12 bar and at 200 °C have achieved low sheet resistance of ~100 $\Omega$ $sq^{-1}$, which is promising for conducting film fabrication.[20] Hydrothermal reduction of GO with ammonia, hydrazine, and urea can dope hexagonal graphene with nitrogen at 3 – 10 at.%.[15,21,22] The doping occurs through the chemical reaction between released ammonia in the hydrothermal reaction mixture at 200 °C. Also, high pressure steam of water showed an efficiency at reducing GO, reaching sheet resistance of 334 $\Omega$ $sq^{-1}$ due to decrease in oxygen functional groups and recovery of $sp^2$ network.[20] Typical wet methods yield reduced GO through thermal deoxygenation and evolution of $CO/CO_2$,[23] reconstructing the graphene network. Although the wet methods reduce GO with N doping, comparative systematic study of GO reduction in water and ammonia for understanding electrical and optical properties is yet to be elaborated.

In this study, we investigate the hydrothermal reduction of GO in aqueous ammonia ($NH_4OH$) and water at temperature range of 25 – 200 °C. We investigate the electrical resistivity, optical band gap, surface chemistry using Fourier Transform Infrared (FTIR) and X-ray photoelectron spectroscopy (XPS), crystallinity (Raman spectroscopy), and morphology of the resulting materials. Our results show that ammonia-mediated hydrothermal reduction produces reduced GO with lower electrical resistivity than water-based reduction at 200 °C. This work elaborates on route for GO reduction and offers mechanistic insights relevant to the development of graphene-based conducting materials.

## 2. Materials and Methods

### *2.1. Materials preparation*

GO was prepared from Madagascar graphite using modified Hummers’ method.[5] The ammonia solution was supplied by Gram-Mol (p.a., assay 25 wt.% aqueous ammonia, $NH_4OH$ with density 0.90 g $cm^{-3}$). An autoclave (30 mL) of Teflon liner, stainless steel shell, lid, base and a pressure cover was filled with the ammonia solution of 10 $cm^3$ and 10 $cm^3$ of 0.1 wt.% aqueous GO dispersion (Figure 1a). The reaction mixture of 10 $cm^3$ of 0.1 wt.% GO and 10 $cm^3$ of water (GO) served for comparison. The ratio was volumetric (1:1, v/v), without any further dilution. After dilution, the final dispersion contained ~7.4 mol $L^{-1}$ $NH_3$ (~13.3 wt.% considering the density of 0.9 g $cm^{-3}$) and ~0.05 wt.% GO (~0.5 mg $cm^{-3}$). Thus, the amount of 20 $cm^3$ of GO-$NH_4OH$ was filled (~67 %), while 10 mL remained empty headspace (33 %). The reaction mixture was firmly sealed with the stainless-steel rod. After firm sealing, the autoclave was placed in a muffle furnace (LT 15/11/B410, Nabertherm GmbH, Germany), heated at 1 °C $min^{-1}$ to the desired reaction temperature of 25, 50, 100, 150, and 200 °C (Figure 1b), held for 2 h, and then allowed to cool naturally to the room temperature inside the closed furnace. The autoclaves were opened after complete cooling at the room temperature, and the dispersions of GO and GO-$NH_4OH$ were collected in the test tubes (Figure 1c). After hydrothermal treatment, the dispersions were placed onto a Teflon sheet and dried at room temperature for 48 hours (Figure S1). After drying, the solid GO and GO-$NH_4OH$ were removed from the Teflon sheet and characterized. The mass of GO and GO-$NH_4OH$ samples prior to the measurements was 5 mg, the thickness was 170 μm, the circular electrode area was 0.19 $cm^2$, and the density was 1.54 g $cm^{-3}$. The electrical resistivity of the solid GO and GO-$NH_4OH$ was measured under compression, as described in the following section.

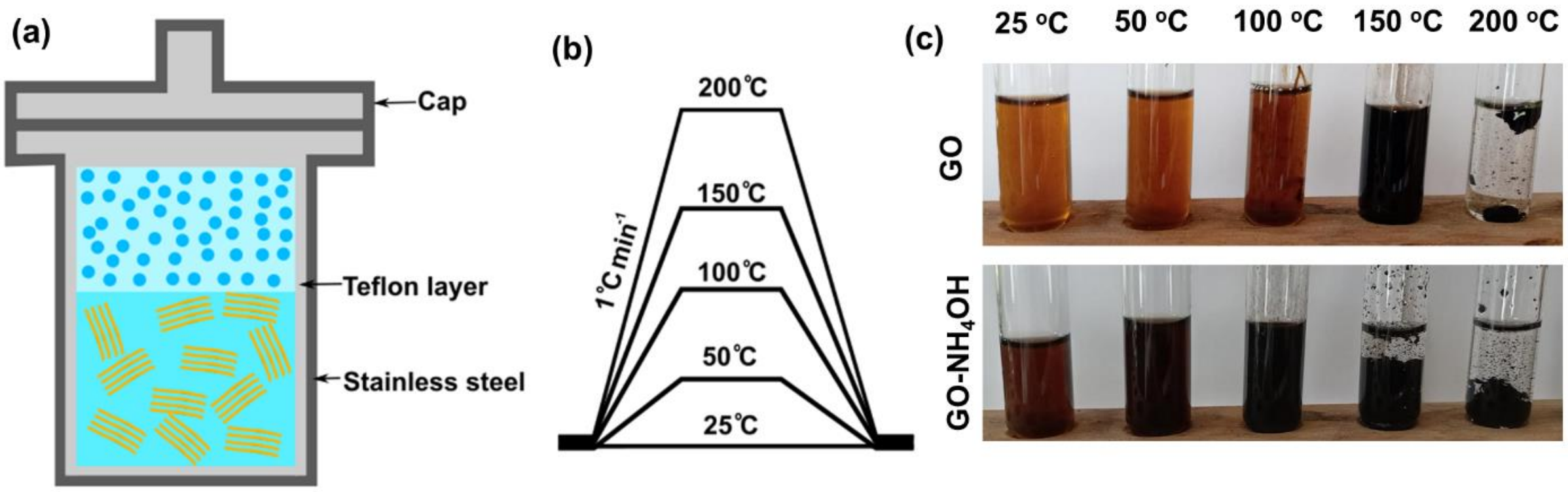

**Figure 1**. Schematic representation of the hydrothermal reduction process. (a) Autoclave containing GO and GO-$NH_4OH$ dispersions. The volume ratio of 0.10 wt.% GO and $NH_4OH$ was 1:1. (b) Heating profile of the reaction mixture. (c) Colloidal dispersions of GO and GO-$NH_4OH$ obtained after hydrothermal treatment in the test tubes.

### *2.2. Materials characterization*

The pH of the colloidal dispersions was recorded using Hana Instruments pH 211 Microprocessor pH meter with a glass electrode glass electrode (HI 1131, 0 – 13 pH, -5 – 100 °C).

Electrical conductivity measurements were carried out using a compression chamber in which the solid-state GO was placed. The compression chamber consisted of two copper electrodes with circular contacts of 0.5 cm in diameter (Figure S2). We polished the electrodes with fine abrasive paper (1 µm) to remove the surface oxides and minimize the electrode-sample contact resistance. The sample was positioned between the copper electrodes and connected to the multimeter (FLUKE 179), which applies a small internal DC test current (< 1.1 mA), while the compression force was applied at 0, 10, 20, 30, 40, 50 and 60 N using a dynamometer (Shimadzu AGS-X 10 KN) at a compression speed of 1.00 mm $s^{-1}$. Considering an electrode area of $1.96 \times 10^{-5}$ $m^2$, we obtained the pressures of 0, 0.51, 1.02, 1.53, 2.04, 2.55 and 3.06 MPa. The density increased from ~1.54 to ~1.92 g $cm^{-3}$ after compression. Electrical resistance ($\Omega$) was measured and converted to electrical resistivity ($\Omega$ m) considering the thickness and the area of a circular pellet (Supplementary Text S1: eq. S1). Electrical resistance of graphene materials as a function of inverse pressure shows linear relationship (eq. S8), and thereby we obtained the intrinsic resistivity of GO and GO-$NH_4OH$ by extrapolation the intercept of the linear regression to $1/p = 0$, corresponding to infinite pressure (Supplementary Text S1). Electrical resistivity was measured three times and the average and standard deviations were reported.

Surface functional groups of hydrothermally reduced GO and GO-$NH_4OH$ were characterized using FTIR spectroscopy (BRUKER, Tensor 27, Germany). Samples were measured by attenuated total reflectance (ATR) on a diamond crystal in the range 4000–400 $cm^{-1}$ with a resolution of 4 $cm^{-1}$ and 64 scans. Baseline was corrected using Origin Pro (2023) in a used defined mode and the peaks were normalized to the maximum peak intensity. FTIR spectra were recorded for samples prepared in three different batches and averaged.

UV-Vis spectra (Perkin Elmer, UV/Vis Lambda 25) were recorded in quartz cuvettes with an optical path length of 1 cm, against a reference of the water solvent and diluted ammonia solution. Prior to measurement, dispersions were diluted four-fold and redispersed for 5 min in an ultrasonic bath (20 kHz) and spectra were recorded within 10 min after sonication to minimize sedimentation. The absorption coefficient was calculated from the Beer-Lambert law as $\alpha = 2.303 \cdot A/d$ ($d = 1$ cm). No separate scattering correction was applied. The reported values therefore correspond to extinction, which includes a scattering contribution. The spectra were fitted to the Tauc equation in the interval 2.48–6.34 eV (≈500–196 nm). UV-vis spectra were recorded for three different batches showing high reproducibility.

A Raman spectrophotometer (Witec Alpha 300R+, Oxford Instruments, UK) with image mapping was used to investigate the ratio of the D-band arising from the defects to the G-band from crystalline dry samples at a laser wavelength of 532 nm and laser power on sample 3 mW. The exposure time was set to 2s and each spectrum is an average of 32 scans. Spectra were fitted in CasaXPS software after linear baseline subtraction in the range 1000 – 1800 $cm^{-1}$. All spectra were normalized to the intensity of the G band or D band, depending on the peak intensity. The D and G bands were fitted with Lorentzian/Gaussian–Lorentzian GL(100) line shapes. Fit quality was assessed by the root-mean-square of the residuals, which was below 2% of the G-band maximum intensity for all spectra. The spectra recorded at three different position showed high reproducibility.

A Scanning Electron Microscope (SEM, Zeiss Sigma 360, Germany) was performed at an accelerating voltage of 0.7-1 kV with a working distance of approximately 3 mm, under high vacuum conditions. Images were acquired using an InLens secondary electron detector, with aperture settings kept consistent across all samples. The SEM images were observed at different positions, and the representative figures were selected.

XPS measurements were performed with an Axis Ultra DLD spectrometer (Kratos Analytical, Manchester, U.K.), equipped with a concentric hemispherical analyser for high-resolution spectroscopy scans and an $K_\alpha$ Al monochromatic source ($h\nu$ = 1486.6 eV) operating at 150 W (15 kV, 10 mA) and an X-ray spot size of $700 \times 400$ $\mu m^2$ in hybrid electromagnetic lens configuration mode. System geometry with respect to sample normal was: X-rays incidence angle 54°, emission angle 0° (source-analyser angle 54°). The residual pressure of the analysis chamber during the analysis was less than $7 \times 10^{-8}$ mbar and the chamber base pressure was $2 \times 10^{-8}$ mbar. For each sample, both survey spectra (0–1200 eV; pass energy: 80 eV, two scans, step size 0.5 eV, dwell time 100 ms) and high-resolution spectra (pass energy: 40 eV, three scans, step size 0.05 eV, dwell time 300ms) were recorded. The surface charge was compensated by an electron flood gun system, and the energy scale was calibrated by setting the C 1s hydrocarbon peak to 284.70 eV in binding energy. Sample mount was done using conductive UHV-grade copper tape from 3M (3M™ Copper Foil EMI Shielding Tape 1181). The data were acquired using Vision2 software (Kratos

Analytical, Stretford, U.K.). Data analysis of the XPS peaks was carried out using a commercial software package (CasaXPS version 2.3.18PR1, Casa Software, Ltd., Teignmouth, U.K.). Peak fitting was performed with no preliminary smoothing. Asymmetric and symmetric Voigt (70% Gaussian and 30% Lorentzian) functions were used to approximate the experimental line shapes of the fitting components after a Shirley-type background subtraction. Relative Sensitivity Factors used for quantification ware taken from the Kratos library files to account for our instrument-specific configuration.

### *2.3.Computational details*

Density functional theory (DFT) calculations were performed with ORCA 5.0.1,[24] using the PBE functional with D4 dispersion correction and the def2-SVP basis set, with implicit water solvation (CPCM). DFT calculations were performed to understand the $NH_3$ and $OH^-$ nucleophilic attacks on GO. GO was modeled as a $C_{30}O_{15}H_{14}$ flake, having 6 ether (C-O-C) and 9 hydroxyl groups, with H-terminated edges. $NH_3$ (charge 0) and $OH^-$ (charge -1) were each placed 3.0 Å from the same ether-bridged carbon. Both systems were closed-shell singlets. Transition states were located by relaxed surface scans followed by OptTS refinement. Transition states were identified from the electronic energy maxima, which gave insights into the ring opening and the new C-N and C-O bond formations.

## 3. Results and discussion

### *3.1.Electrical resistivity of hydrothermally reduced GO*

The solid state GO and GO-$NH_4OH$ were produced from hydrothermally reduced GO, exhibiting colors ranging from yellow to dark (Figure S1a,b). The color darkens with increasing treatment temperature due to thermal reduction and the progressive removal of oxygen functionalities, consistent with the $sp^2$ conjugated domains and reduction of the optical band gap. The solid GO and GO-$NH_4OH$ are electrically conducting, showing a linear relationship between electrical resistivity and inverse pressure (Figure 2a,b). The decrease in electrical resistivity with increasing pressure is attributed to the formation of firm contacts between graphene layers. These firm contacts eliminate contact resistance, enabling electron transport across graphene-to-graphene interfaces within well-contacted graphene network.[25] Thus, electrical resistivity at an infinite pressure yields an intrinsic resistivity (Supplementary Text S1) of the compacted flakes, corresponding to a contacted graphene network and unimpaired transport.

The electrical resistivities of GO and GO-$NH_4OH$ decrease with temperature, reaching 0.14 $\Omega \cdot m$ and 0.11 $\Omega \cdot m$ at 200 °C, respectively (Figure 2c). Intrinsic resistivity difference decreases with temperature (25 – 150 °C), reaching a plateau (150 – 200 °C) (Figure 2d). The plateau at 150 °C suggests the reducing efficiency of ammonia and water become similar. This indicates that GO-$NH_4OH$ can be significantly reduced due to the presence of ammonia, acting as a nucleophile with a lone pair of electrons, reducing GO through nucleophilic attack on electrophilic carbons within epoxy groups via ring-opening, and as a base abstracting hydrogen from hydroxyl groups, restoring $sp^2$ carbon network.[26] In contrast, the electrical resistivity of GO decreases due to thermal reduction of oxygen functional groups by water. Ionic product of water increases from $1.02 \cdot 10^{-14}$ at 25 °C to $4.89 \cdot 10^{-12}$ at 200 °C,[27] forming hydroxyl ions $OH^-$ nucleophiles. Deoxygenation of GO occurs through dehydration of hydroxyl groups and ring-opening of epoxy groups, partially restoring the $\pi$ conjugated network and decreasing the electrical resistivity.[28] Deoxygenation at higher temperatures occurs via the evolution of CO and $CO_2$ from thermally liable oxygen functional groups. Thus, ammonia contributes to the reduction of GO, resulting in an electrically conducting graphene structure.

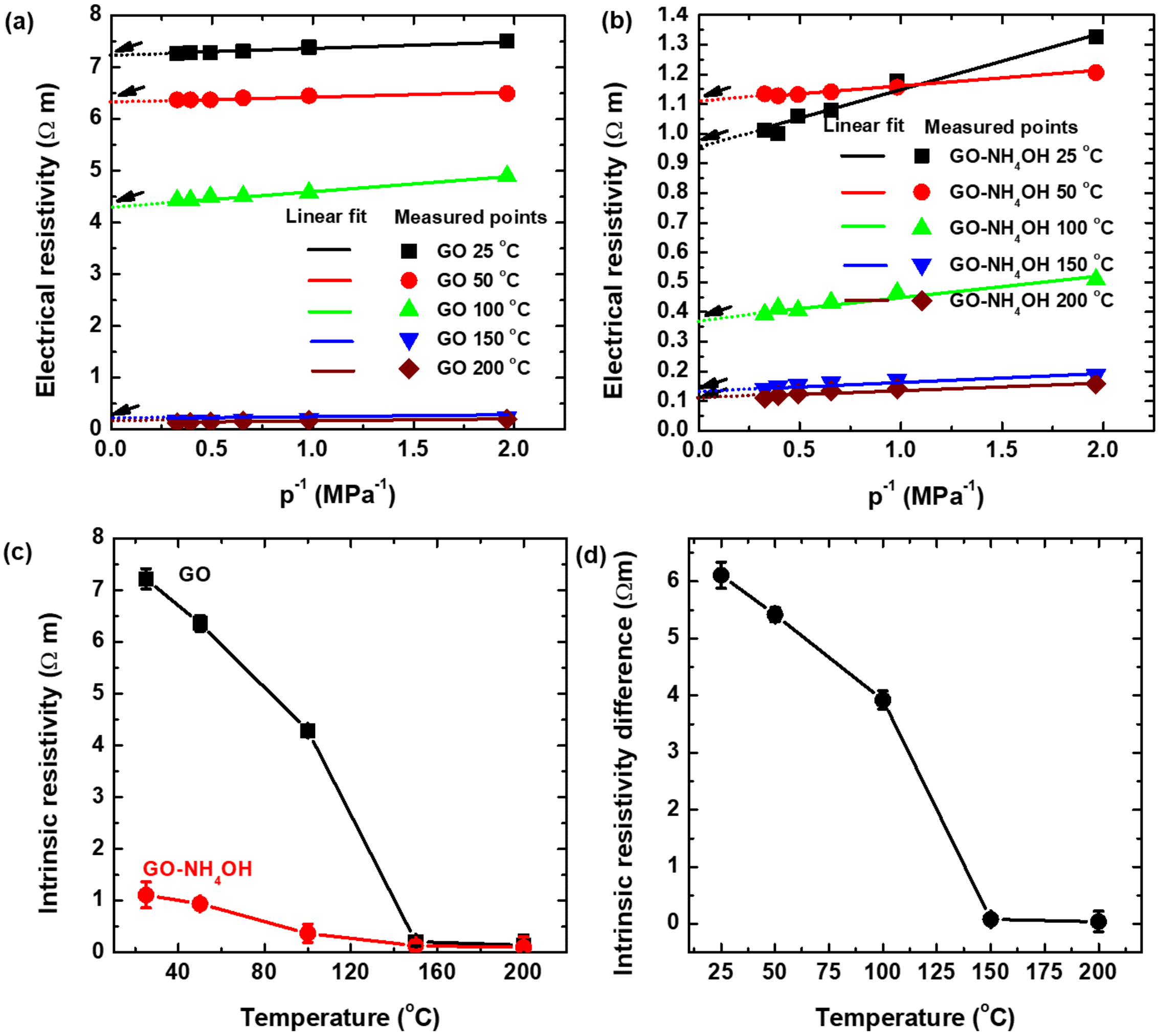

**Figure 2.** Hydrothermally reduced GO at the temperatures of 25 – 200 °C. Plots of the electrical resistivity as a function of inverse pressure for (a) GO and (b) GO-$NH_4OH$. (c) Intrinsic resistivity obtained from the intercept at y-axis of (a) and (b) as a function of temperature. (d) Intrinsic resistivity difference against the temperature. Electrical resistivity against an inverse pressure at the intercept of $1/p = 0$ corresponds to the intrinsic resistivity. The curves show linearity at 0.5 – 3.5 MPa for the tested GO and GO-$NH_4OH$. Linear regression parameters were shown in Table S1.

The Raman spectra of GO show a characteristic G band from in-plane stretching of $sp^2$ carbon and a D band from the distorted lattice of $sp^3$ carbon atoms (Figure 3a-e, 3$a_1$-$e_1$). Deconvoluted D and G bands reveal the first-order Raman modes: the D* band, associated with $sp^3$-hybridized carbon, whose intensity is inversely proportional to the O/C ratio; the D″ band, attributed to the amorphous phase; and the D′ band, associated with intra-valley resonance with the G band. The D* band appears at elevated temperatures, becoming prominent at 150 and 200 °C for GO, whereas it appears already at 50 °C for GO-$NH_4OH$, indicating an earlier onset of reduction. The higher D*/G ratio of GO- $NH_4OH$ compared with GO (Figure S3), along with the simultaneous increase in D*/G and decrease in O/C ratio (Figure 4a,b; Tables S5 and S6), confirms efficient reduction in ammonia. The O/C ratio of GO reached 0.14, while the O/C ratio of GO-$NH_4OH$ reached 0.13 at 200 °C. The pronounced decrease in surface oxygen concentration and O/C ratio indicates restoration of the $sp^2$ carbon network, which accounts for the marked drop in electrical resistivity with increasing reduction temperature.

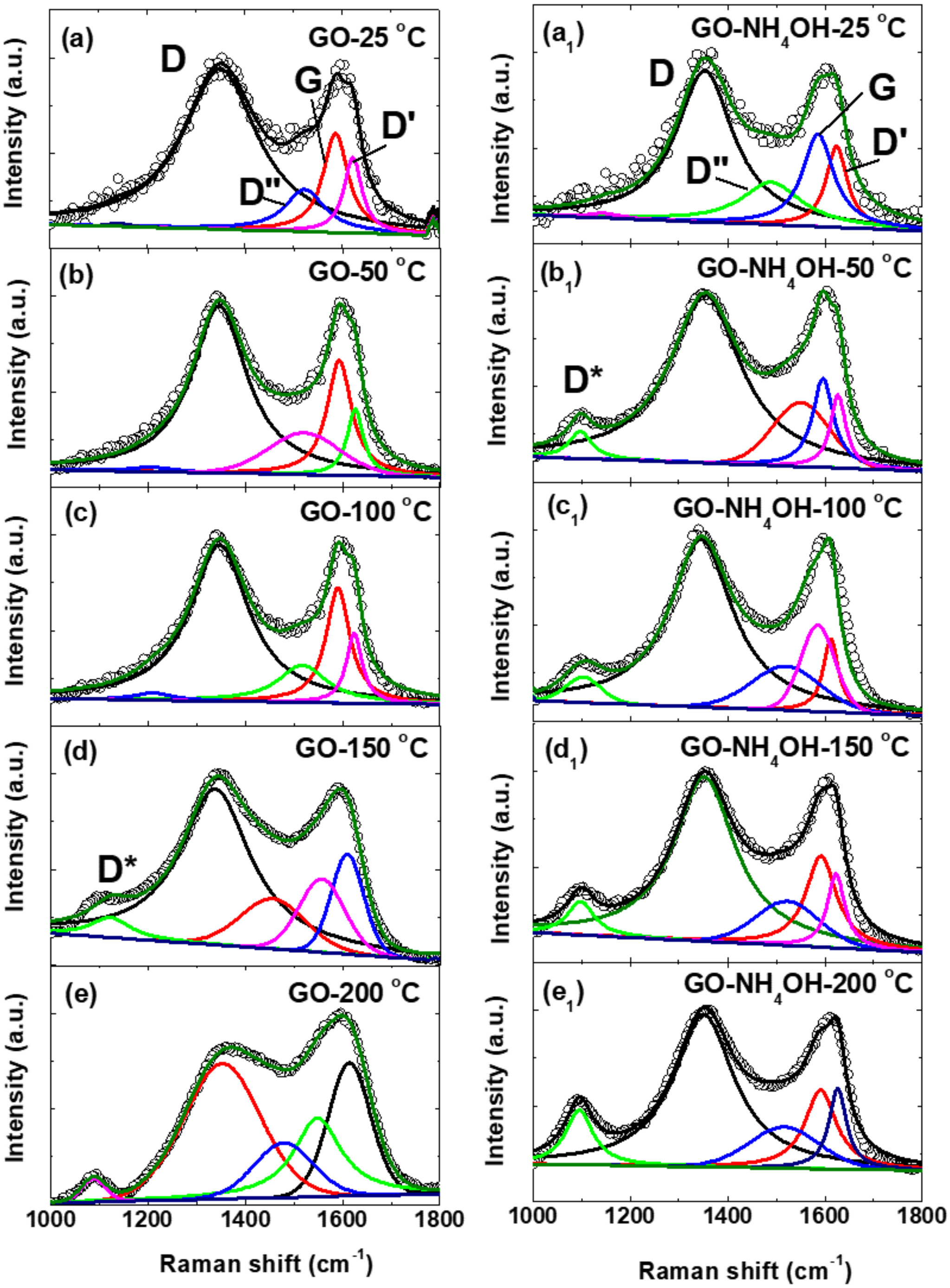

**Figure 3.** Raman spectra of GO and GO-$NH_4OH$. (a-e) GO hydrothermally reduced in aqueous dispersion. ($a_1$-$e_1$) GO hydrothermally reduced in aqueous $NH_4OH$ medium. The open circles represent the measured data, and the solid lines represent the fits. Fitting parameters were represented in Tables S2 and S3.

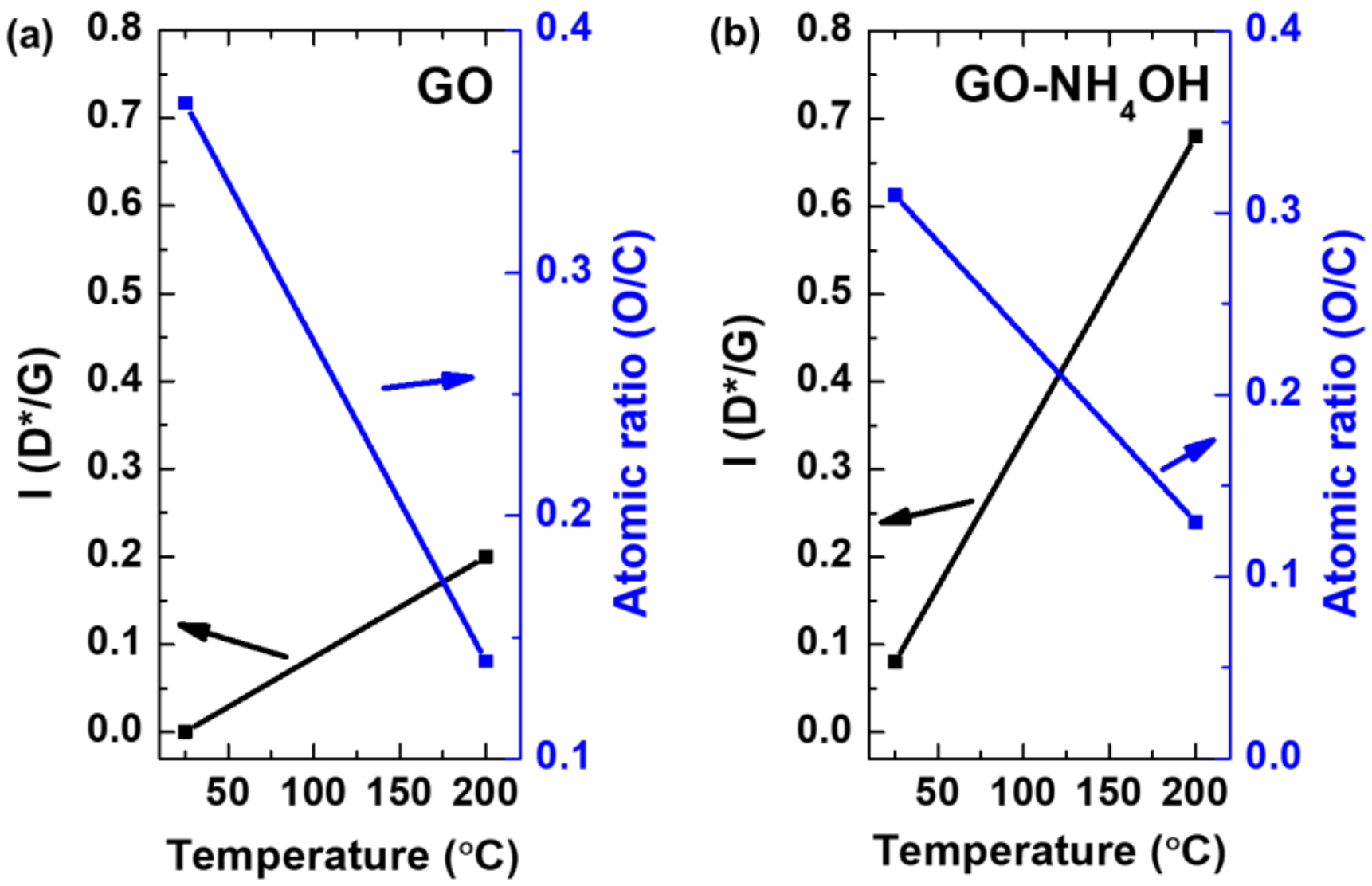

**Figure 4.** The D*/G ratio and atomic ratio of O/C of (a) GO and (b) GO-$NH_4OH$ treated at 25 and 200 °C.

### *3.2.Optical properties of hydrothermally reduced GO*

The optical properties of the GO colloids were examined to understand their stability and the charge transfer interactions of nitrogen-doped graphene. Colloidal dispersions of GO in water were stable due to the presence of oxygen functional groups that induce either positive or negative surface charge on GO at the certain pH. Pure GO dispersions of 0.1 wt.% had pH of 5.30, while GO-$NH_4OH$ dispersions had pH of 12.01 at the temperature of 25 °C. For example, pH of the GO-$NH_4OH$ dispersion decrease from 12.01 at 25 °C, 11.07 at 50 °C to 10.20 at 100 °C. The decreasing tendency of pH against the temperature is assigned to the dissociation of water, whose $H^+$ ions contribute to acidity. According to pH of the colloidal dispersions, the surface functional groups can induce different charges on the graphene surface: highly acidic pH induces a neutral or slightly positive charge on the GO layers due to protonation of the oxygen surface functional groups, while basic pH induces a negative surface charge due to dissociation of the surface functional groups.[29] The colloidal dispersions of GO are electrostatically stabilized in basic pH environments, while under acidic conditions the GO colloids are less hydrophilic and form aggregates.

Colloidal dispersions of GO exhibit prominent optical absorption bands due to $\pi \rightarrow \pi^*$ (230 nm) transitions of the conjugated benzene ring and $n \rightarrow \pi^*$ (300 nm) transitions from unpaired electrons on oxygen functional groups.[30] The GO dispersions at an acidic pH possess a negative surface charge,[31] resulting in high colloidal stability. Upon the addition of ammonia, the optical absorption band of π electrons decrease in intensity with the shift to a higher wavelength region, while the band from free oxygen electrons disappears, indicating the charge transfer interactions between nitrogen species and graphene (Figure 5). The maximum absorbance intensity at 230 nm decreases with temperature. The optical absorbance of pure GO dispersion decreases from 0.75 at 25 °C to 0.43 at 150 °C, while the absorbance is nearly zero at 200 °C. In contrast, the decrease in optical absorbance of GO in the presence of ammonium solution is more pronounced, dropping from 0.72 at 25 °C to 0.10 at 100 °C, with the absorbance at 150 °C also approaching zero. The decrease in optical absorbance indicates precipitation of GO layers due to the reduction process. Reduction of GO leads to a decrease in the number of oxygen functional groups. These groups are responsible for maintaining a positive surface charge in acidic conditions or a negative surface charge in basic conditions, which stabilizes graphene colloids. However, at elevated temperatures reduction occurs, the layers of reduced GO become more hydrophobic, and attractive van der Waals interactions[32] become dominant between the layers. The graphene layers attract each other, form large agglomerates, and precipitate. Thus, the reduced GO colloids stabilize through energy minimization and precipitation.

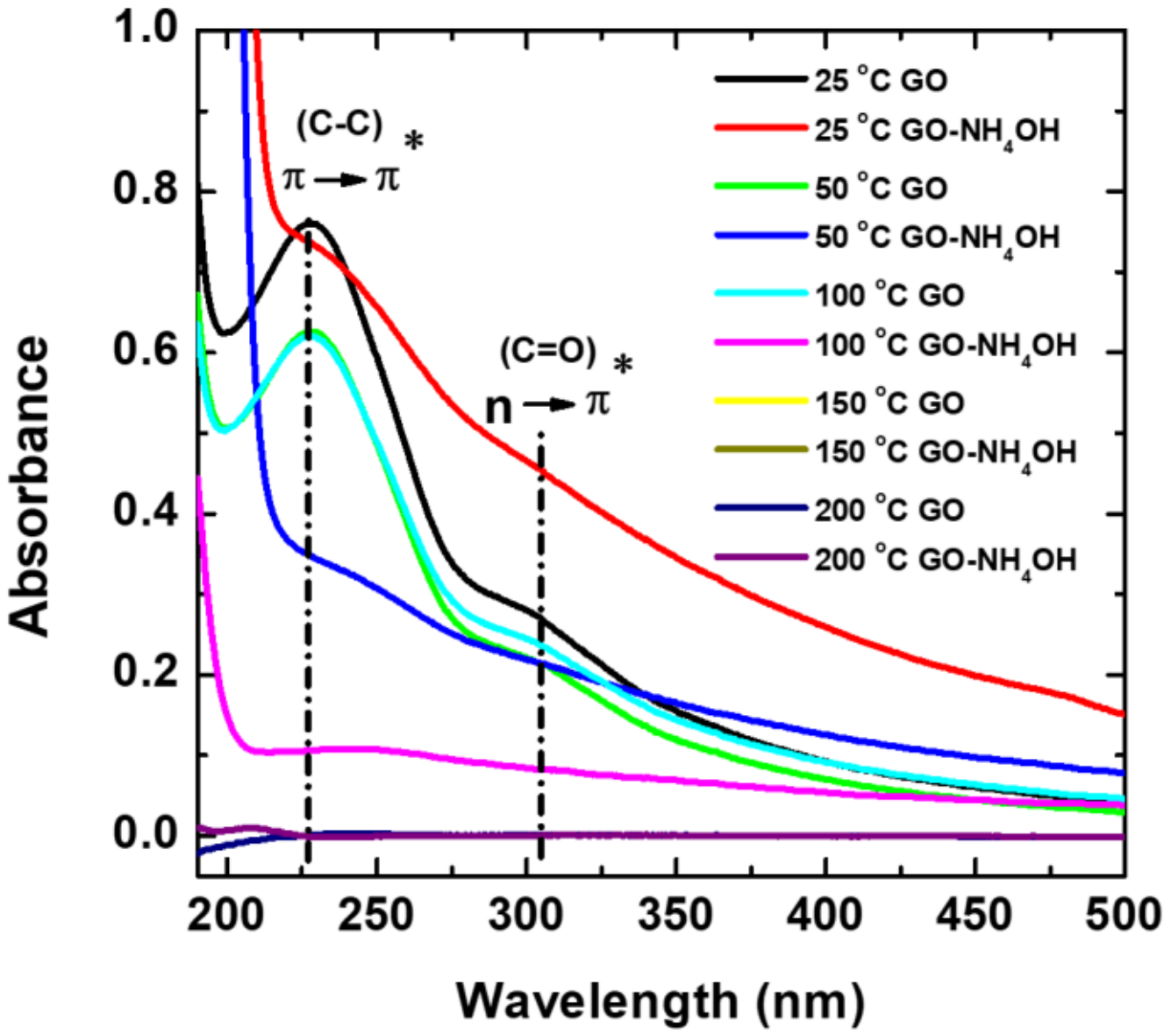

**Figure 5.** UV-vis spectra of the colloidal dispersions of GO and GO-$NH_4OH$ hydrothermally treated at the temperature range of 25 – 200 °C.

The clear optical absorption bands of GO and GO-$NH_4OH$ are suitable for the optical band gap estimation using the Tauc’s expression:[33]

$$(\alpha h\nu)^{1/n} = A(h\nu - E_g) \qquad (1)$$

where α is the absorption coefficient of the GO dispersion estimated from Lambert-Beer law, $h\nu$ is the photon energy, $E_g$ is the optical band gap, A is an energy-independent constant, and $n$ is an exponent representing the nature of the transition. The UV-vis spectra were converted to Tauc plots for indirect (n = 2) and direct (n = 1/2) transitions,[34] as shown in Figure S4. The GO is disordered, consisted of nanometer sized $sp^2$ domains in the $sp^3$ matrix, and the optical band gap was calculated considering the indirect transition for amorphous semiconductors, following the plot $(\alpha h\nu)^{1/2}$ against the energy $h\nu$, as widely adopted model.[35] Also, the optical band gap was estimated for a direct band gap recombination using the plot $(\alpha h\nu)^2$ against $h\nu$ for comparison with the literature values.

GO and GO-$NH_4OH$ exhibit the characteristic band gaps estimated for direct and indirect transitions (Figure 6). The optical band gap decreases with resistivity and temperature due to reduction phenomena. The optical band gap of GO dispersed in water decreases from 3.33 to 1.60 eV, while the optical band gap of GO-$NH_4OH$ decreases from 1.58 to 0.64 eV, following the indirect transition model (Figure 6a,b). An indirect transition model exhibits the lower optical band gap and the decreasing tendency with reduction due to decreasing in the O/C ratio (Figure 4). The decreasing trend of the optical band gap with temperature and O/C content is reasonable for a decrease in the electrical resistivity. Reduction of oxygen on graphene leads to an increase in the size of $sp^2$ domains, leading to a decrease in the optical band gap.[36–39] Those $sp^2$ domains become larger upon reduction and more connected due to formation of percolation pathways for hopping transport,[40] which is responsible for a decrease in the electrical resistivity and the optical band gap. On the other hand, the direct transition model almost does not show decreasing tendency with temperature (Figure 6a,b), despite the decrease in the O/C and electrical resistivity. The Tauc model was originally developed for amorphous germanium, considering the indirect transition as widely accepted for disordered GO.[35] Reduction of GO converts $sp^3$ to $sp^2$ carbon atoms, restoring π conjugation across the graphene surface.[41] As the π conjugation extends, the energy levels of valence and conduction bands move closer to each other, leading to a decrease in the optical band gap. Narrowing the optical band gap through reduction supports the decrease in the electrical resistivity of GO with temperature.

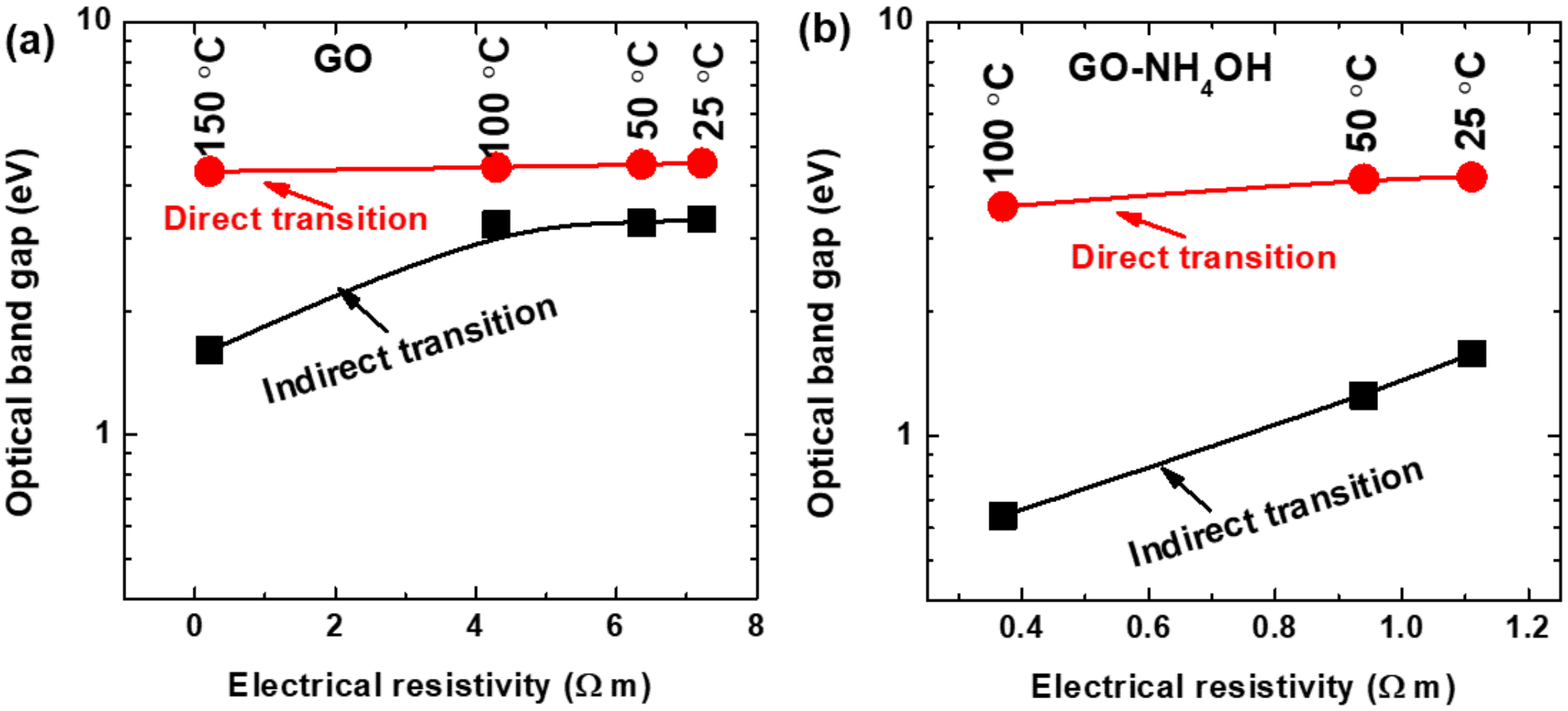

**Figure 6.** Optical band gap determined from Tauc model for direct and indirect transitions against electrical resistivity and temperature. (a) Hydrothermally reduced GO. (b) Hydrothermally reduced GO-$NH_4OH$. The optical band gaps at 150 and 200 °C were not determined because of instability of GO dispersion. Optical band gap values with the fitting correlation coefficients were shown in Table S4.

### *3.3.Structural properties and morphology of GO*

The functional groups are prominent in hydrothermally reduced GO within the temperature range of 25–200 °C (Figure 7). GO and GO-$NH_4OH$ hydrothermally reduced at 25 °C exhibit distinctive FTIR bands including epoxy groups (C-O-C) at 1068 $cm^{-1}$, hydroxyl groups (O-H) at 1410 $cm^{-1}$ from deformation and bending vibrations, aromatic groups (C=C) at 1603 $cm^{-1}$ from $sp^2$ carbon, carbonyl/carboxyl groups (C=O) at 1736 $cm^{-1}$, and a broad hydroxyl band at ~3000 $cm^{-1}$ associated with intercalated water molecules and extensively hydrogen-bonded surface hydroxyl groups.

The epoxy groups (1068 $cm^{-1}$) significantly decrease at the reduction temperature of 150 – 200 °C for GO-$NH_4OH$, while hydroxyl and aromatic carbon bands shift to higher frequencies. The blue shift of the hydroxyl stretching band indicates disruption of the hydrogen bonding network on the graphene surface.[42] Strong hydrogen bonds, characterized by O-H stretching vibrations in the range of 1800–2800 $cm^{-1}$ are weakened during thermal reduction, causing the remaining isolated or weakly bonded hydroxyl groups to vibrate at their frequencies. The shift of the aromatic carbon band to higher wavenumbers (from 1603 $cm^{-1}$ toward 1620–1635 $cm^{-1}$) suggests restoration of the $sp^2$ conjugated network through the reduction process.[43] This blue shift reflects the formation of larger and more extended aromatic domains as oxygen functionalization decreases and $sp^2$ hybridization is restored.

The broad hydroxyl absorption band at ~3000 $cm^{-1}$ observed at 25 °C splits into three resolved peaks at higher temperatures, corresponding to hydroxyl groups in distinct hydrogen bonding environments: isolated (free), weakly hydrogen-bonded, and strongly hydrogen-bonded O-H groups. The epoxy band remains prominent for GO across the temperature range studied, whereas it is substantially diminished for GO-$NH_4OH$ at 150 °C. This contrast demonstrates the greater efficiency of ammonia as a reducing agent during hydrothermal treatment due to nucleophilic attack on epoxy groups leading to their removal or conversion to nitrogen-containing functionalities.

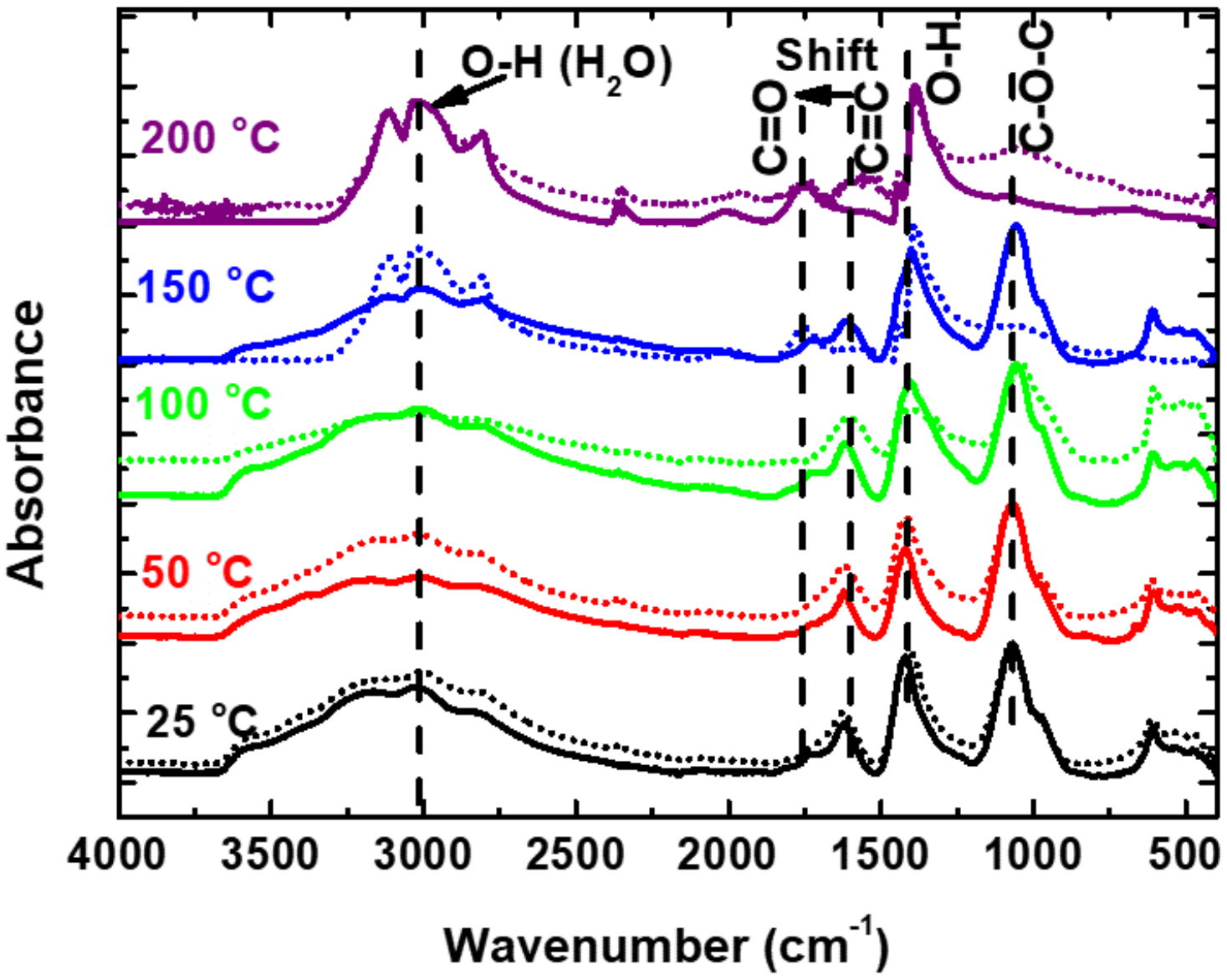

**Figure 7.** Structure and functionalities of GO. The FTIR spectra of GO (full line) and GO-$NH_4OH$ (dashed line) at 25 – 200 °C.

SEM micrographs show the presence of layered GO structures at 25 °C for GO and GO-$NH_4OH$ (Figures 8a-e, $a_1$-$e_1$). The layers display a smooth, flat morphology with well-defined edges, characteristic of highly oxidized GO stabilized by hydrophilic oxygen functionalities and intercalated water molecules. Increasing the temperature causes gradual exfoliation of the GO layers due to removal of oxygen functional groups, which evolve as the gaseous phase. The graphene layers wrinkle and fold at 50 – 100 °C, owing to evolution of functional groups in the form of $CO_2$, CO, and $H_2O$. The exfoliation of stacked graphene into individual layers was accompanied by $H_2O$, CO, and $CO_2$ evolution.[44] Pronounced crumpling and scrolling is evident at 150 °C because the graphene layers become hydrophobic, the van der Waals forces become dominant, leading to the collapse of graphene-like structure.

GO and GO-$NH_4OH$ treated at 200 °C exhibit highly porous, fragmented structures with extensive interconnected networks of crumpled nanosheets. During hydrothermal reduction, GO undergoes disproportionation, producing large amounts of $CO_2$ (about a quarter of the original GO mass), organic acidic fragments, and CO, creating macroscopic voids in the structure.[41] High temperatures facilitate gas evolution ($CO_2$ from decomposition of oxygen moieties and $H_2O$) and weight loss (~30%) generates vacancies and topological defects.[45] This intensive reduction and gas evolution transforms the layered GO into highly porous reduced GO, with the porosity of ~ 4 pores/$\mu m^2$ (Figure S5). The GO-$NH_4OH$ system displays a similar porous morphology with the porosity of 3.7 pores/$\mu m^2$. Microscopical observations suggest the presence of large macropores of several hundreds micrometers in size. Thus, the evident morphological changes occur due to the gas evolution and reduction phenomenon.

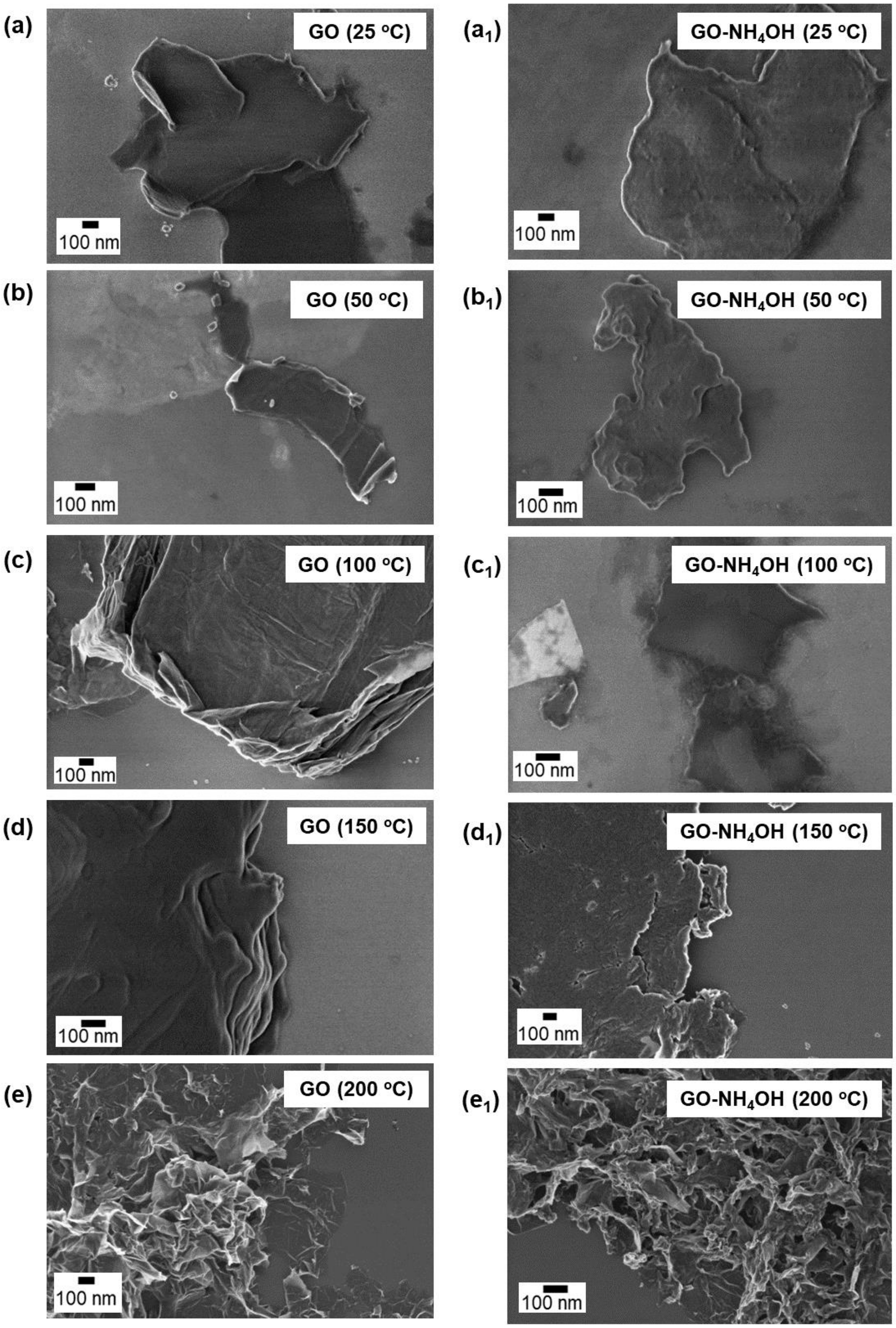

**Figure 8.** SEM micrographs of the hydrothermally reduced GO and GO-$NH_4OH$. (a – e) GO aqueous dispersion treated at 25 – 200 °C. ($a_1$ – $e_1$) GO-$NH_4OH$ treated at 25 – 200 °C.

### *3.4. Mechanistic model of GO reduction process*

The chemical structure and composition of GO and GO-$NH_4OH$ dispersions at 25 and 200 °C were examined by high-resolution XPS for C 1s, O 1s, and N 1s to elucidate the nature of the functional groups present and to confirm the extent of reduction (Figure 9). The spectra are deconvoluted into their components for better understanding of GO, GO-$NH_4OH$ structures and reduction mechanism.

The C 1s of GO at 25 °C shows aromatic C = C atoms from $sp^2$ carbon, C-C/C-H from $sp^3$ carbon, oxygen functionalities including epoxy (C-O), carbonyl (C = O), and carboxyl (O = C – OH) functional groups (Figure $9a_0$). The oxygen functional groups confirm the high degree of oxidation of GO, with an O/C ratio of 0.37 ± 0.04 (Table S5) typical for GO.[40] The O 1s displays a broad peak, which, after deconvolution reveals distinct epoxy and hydroxyl components (Figure $9b_0$). N 1s shows a peak at 401.17 eV from residual nitrogen contamination in the form of protonated amine or ammonium ($NH_x$) remaining after GO synthesis (Figure $9c_0$). After hydrothermal reduction of GO at 200 °C, the oxygen content at C 1s decreased nearly half, with the O/C ratio of 0.14 (Tables S5, S6) (Figure $9a_1$). O 1s resolves into two bands from carbonyl/carboxyl and residual C–O hydroxyl/epoxy species that remain stably localized at the reduced GO layers (Figure $9b_1$). The N 1s peak shifts to a lower binding energy of 399.41 eV, corresponding to pyrrolic nitrogen,[21] with a content remaining below ~1 at. % (Table S6). Thus, GO can be substantially reduced in water at 200 °C. Ionic product of water increases at elevated temperatures,[27] producing $OH^-$ nucleophiles that attack electrophilic oxygen functionalities, resulting in reduced GO.

GO-$NH_4OH$ contains ammonia, which can accelerate the reduction process in an aqueous environment. Before thermal reduction at 25 °C, GO-$NH_4OH$ exhibits distinctive C 1s, O 1s, and N 1s peaks. The C 1s has the components of aromatic $sp^2$, $sp^3$ carbon atoms, oxygen functional groups such as epoxy, carbonyl, and carboxyl (Figure $9a_2$). The O 1s shows a broad peak, where carboxyl and hydroxyl groups overlap (Figure $9b_2$). Notably, the N 1s has a main peak at 401.54 eV from nonbonded N attributed to $NH_4OH$ on the graphene surfaces and the shoulder peak at 399.47 eV attributed to pyrrolic nitrogen.[46] This suggests doping with pyrrolic nitrogen at 25 °C, likely occurring through a chemical reaction between ammonia released $NH_4OH$ and the carboxyl functional group. Ammonia reacts with the carboxyl and hydroxyl functional groups, forming intermediates such as amides and amines, which are then decarboxylated to pyrrole.[21] After the thermal treatment at 200 °C, the oxygenated carbon components of C 1s, such as carboxyl, carbonyl, and epoxy groups, decrease significantly, while the oxygen species of O 1s from the carboxyl and carbonyl group remain, suggesting partial reduction (Figure 9$a_3b_3$). Nevertheless, the concentration of oxygenated species decreased nearly threefold following reduction in aqueous ammonia, and the O/C ratio decreased from $0.31 \pm 0.04$ to $0.13 \pm 0.01$ (Tables S5). After reduction, the N 1s shows that nonbonded nitrogen desorbed at elevated temperature, and only bonded pyrrolic nitrogen remained in the reduced graphene structure (Figure 9$c_3$). Nitrogen doping occurs at 25 °C and remains stable after the thermal reduction at 200 °C, indicating that doping is predominantly chemical rather than thermal. After thermal treatment, the bonded pyrrolic nitrogen remains stable in the structure at a concentration of $1.20 \pm 0.23$ at.% (Table S6).

The XPS spectral analysis demonstrate reduction of GO in aqueous and ammonia environments. Both, water and ammonia act as reducing agents of GO through nucleophilic attacks on oxygen functional groups on graphene. The reduction process restores $sp^2$ carbon network and promote π-conjugation on the graphene surface. These electronic changes lead to decrease in the optical band gap and electrical resistivity of graphene structure.

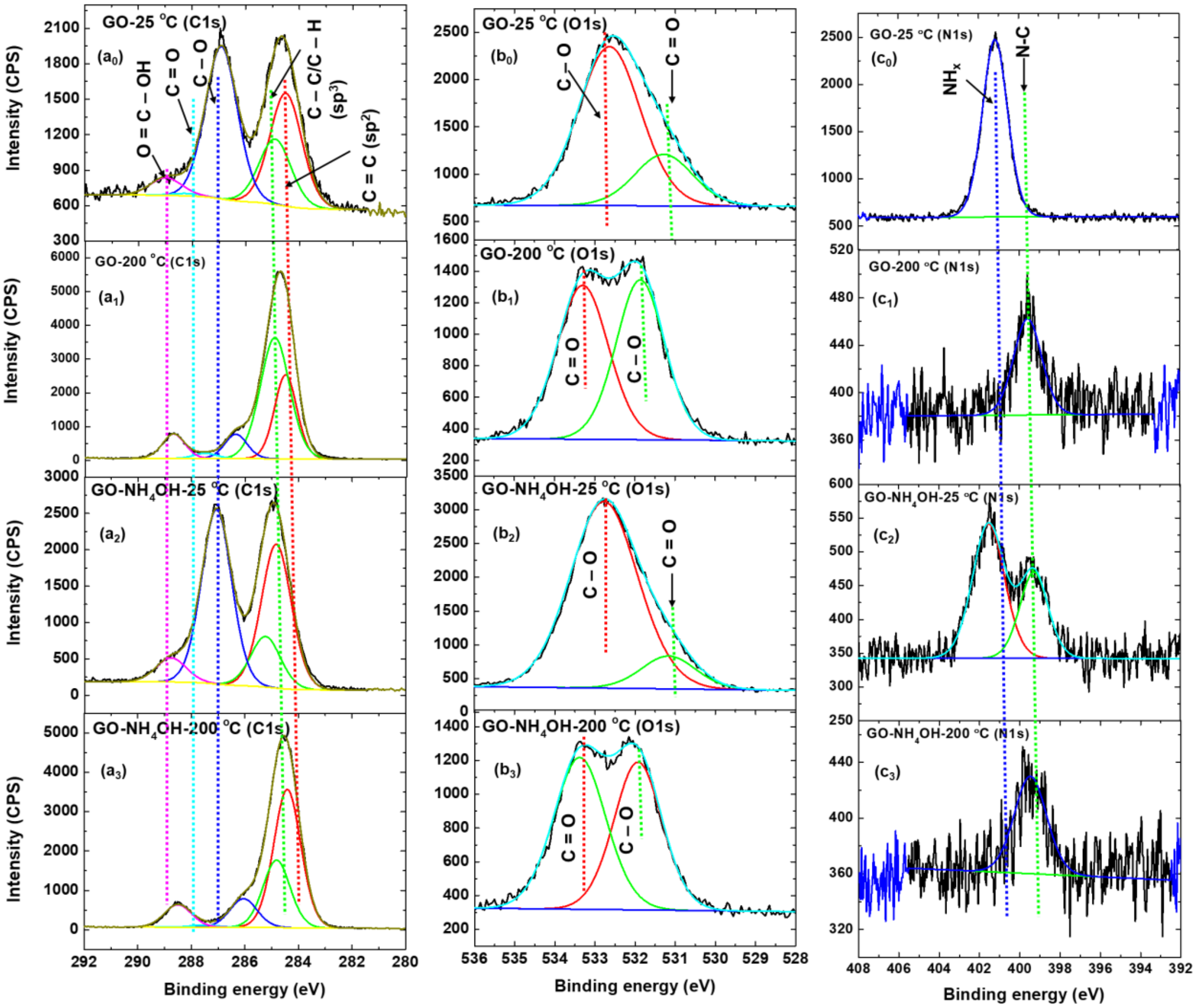

**Figure 9.** XPS spectra of GO and GO-$NH_4OH$ hydrothermally treated at 25 and 200 °C. C1s of ($a_0$) GO at 25 °C, ($a_1$) GO at 200 °C, ($a_2$) GO-$NH_4OH$ at 25 °C, ($a_3$) GO-$NH_4OH$ at 200 °C. O1s of ($b_0$) GO at 25 °C, ($b_1$) GO at 200 °C, ($b_2$) GO-$NH_4OH$ at 25 °C, ($b_3$) GO-$NH_4OH$ at 200 °C. N1s of ($c_0$) GO at 25 °C, ($c_1$) GO at 200 °C, ($c_2$) GO-$NH_4OH$ at 25 °C, ($c_3$) GO-$NH_4OH$ at 200 °C. Fitting parameters with the peak positions were shown in Table S7.

Nitrogen incorporation in the structure of GO is demonstrated using DFT simulations (Figure 10). The nucleophiles of $NH_3$ and $OH^-$ were placed above the C of C-O-C on the GO structure at the initial distance of 3 Å (Figure 10$a_0$,$b_0$). The $NH_3$ nucleophile approaches to the C atom, reaching the transition state at $\Delta E = 7.08$ kcal $mol^{-1}$, and the C-N distance of 1.51 Å (Figure 10$a_1$). On the other hand, abundant $OH^-$ groups in ammonia solution bind to ether-bridged carbon of GO without a barrier ($\Delta E \approx -45$ kcal $mol^{-1}$) (Figure 10$b_1$), and subsequent opening of the C-O-C bridge requires only $\Delta E$ = ~4.5 kcal $mol^{-1}$ (Figure $10b_2$). Thus, the $OH^-$ addition converts ether groups into hydroxyl/carbonyl functionalities, while $NH_3$ introduces covalently bound N to GO structure. Considering the amount of covalently doped N of ~1.12 ± 0.40 at.% (Table S6), the presence of N is minor. Our finding of decreasing the electrical resistivity with hydrothermal reduction can be supported with evolution of O as $CO_2$ and restoring of the $sp^2$ network with temperature due to deoxidation.[17,47]

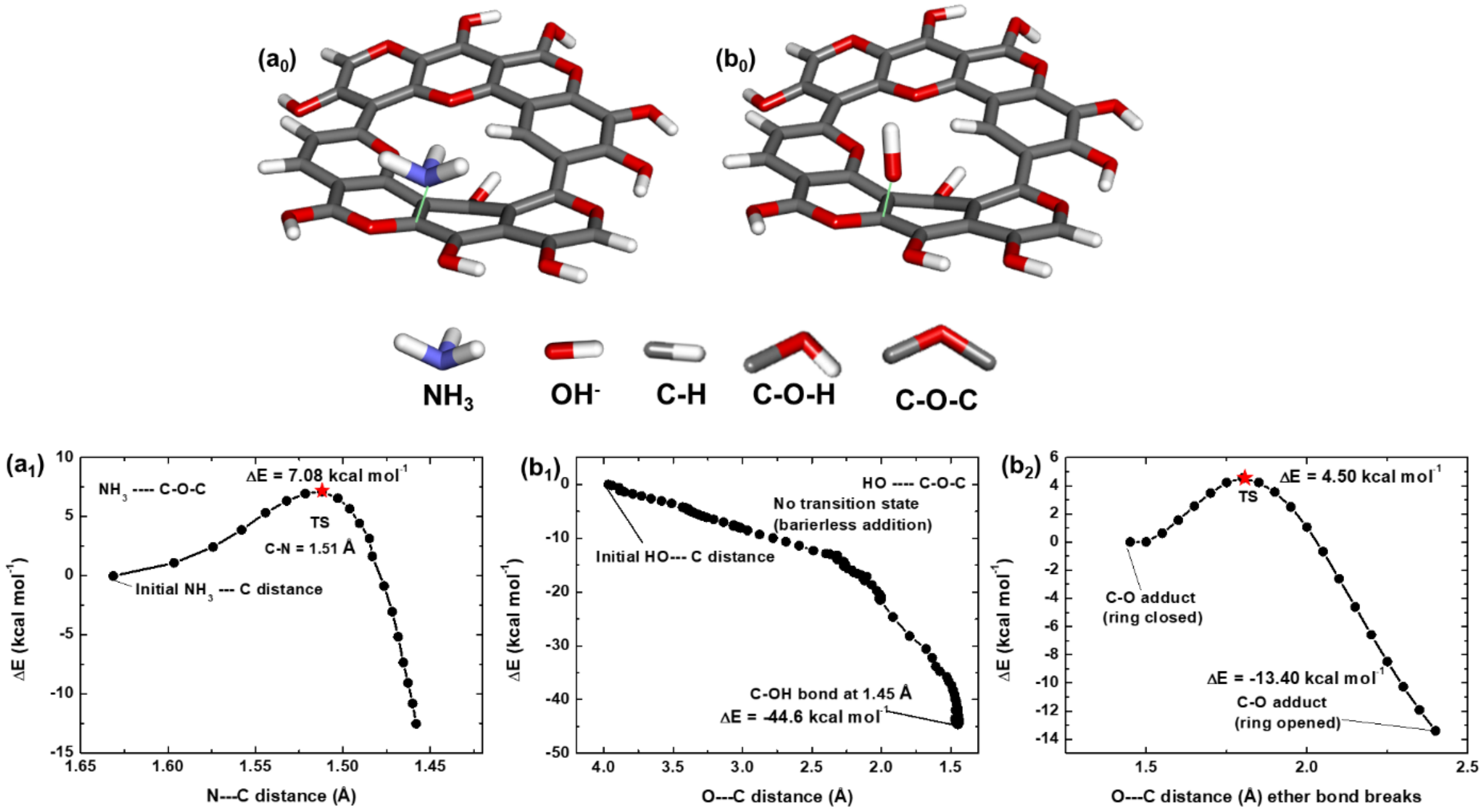

Figure 10. DFT study of nucleophilic $NH_3$ and $OH^-$ attacks on the GO layer. ($a_0$) Model of the $NH_3$ attack on C-O-C group of GO. ($a_1$) Electronic energy against the N---C distance during the $NH_3$ attack on C-O-C. ($b_0$) Model of the $OH^-$ attack on the C-O-C group of GO. ($b_1$) Electronic energy during the OH attack on the C atom of the C-O-C group, forming a C-OH bond. ($b_2$) Further ring opening reaction forming a C-O group.

We propose a mechanism for the hydrothermal reduction of GO, consistent with our experimental observations (Figure 11). The model structure shows well-aligned GO layers at 25 °C (Figure 11a). As the temperature increases, the GO layers wrinkle and fold due to energy minimization during the thermal evolution of $CO_2$, which accounts for a significant fraction of the original mass of the GO.[48] Wrinkling of the layers observed by SEM after hydrothermal reduction resembles the progressive rippling reported for GO reduced by ion irradiation.[49] Additionally, water molecules intercalated between the layers vaporize during the hydrothermal treatment, contributing to layer separation and wrinkling. A rough, irregular surface is evident in the SEM micrographs after hydrothermal treatment at 200 °C (Figure 11b); the accompanying restoration of the $sp^2$ network results in the lowest electrical resistivity of reduced GO.

The decrease in the electrical resistivity is consistent with the decrease in the O content in reduced GO and GO-$NH_4OH$ at 25 and 200 °C. FTIR analysis suggests almost complete disappearance of the C-O-C band and a partial decrease in the C=O band intensity after GO reduction at 200 °C due to oxygen evolution (Figure 7). Reduction of oxygen functional groups occurs effectively on both sides of the GO layers.[50] Also, the progressive increase in the intensity of the D*/G ratio suggests a decrease in the oxygen content (Figure S3), which is consistent with XPS elemental composition. This was reflected as a significant decrease in the O/C ratio after reduction of GO and GO-$NH_4OH$ at 25 and 200 °C (Figure S5,6). The decrease in the electrical resistivity and the optical band gap is directly related with the decrease in the oxygen content of GO and conversion of functionalized $sp^3$ carbon atoms back to $sp^2$ carbon.[51] Restoration of the conjugated π network increases the density of delocalized charge carriers, lowering the resistivity of the reduced GO. Structural changes in GO and GO-$NH_4OH$ arise from the loss of oxygen functionalities as $CO_2$ and water, producing the rough surface morphology.

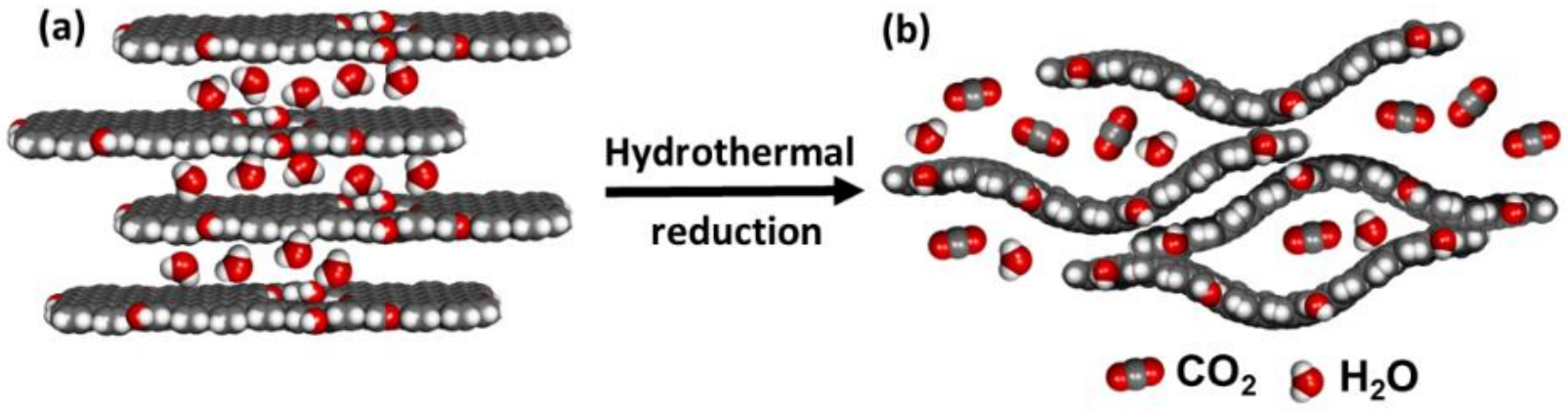

**Figure 11.** Structural changes of GO morphology. (a) Layered structure of GO at 25 °C before hydrothermal reduction. (b) Wrinkled and folded structure after hydrothermal reduction at 200 °C. The models were derived based on the chemical composition and morphology results obtained at 25 and 200 °C.

## 4. Conclusions

In this work, hydrothermal reduction of GO in water and in aqueous ammonia was compared over 25 – 200 °C. Both media reduced GO effectively, lowering the O/C ratio from 0.37 to 0.14 in water and 0.13 in aqueous ammonia at 200 °C, with corresponding resistivities of 0.14 and 0.11 Ω·m, and optical band gaps of 1.60 and 0.64 eV. The near-identical degree of reduction shows that ammonia does not promote deoxygenation, while it is responsible for N doping (1.20 ± 0.23 at.%) through nucleophilic attack of $NH_3$ on C-O-C functional groups. Aqueous ammonia provides a single-step route to N doping of GO without strong reducing agents. This route provides higher electrical resistivity and modest nitrogen content than the other chemical or thermal methods. Future work will focus on increasing nitrogen incorporation into the GO structure through tuning the aqueous ammonia concentration and reaction time, followed by electrochemical device performance testing.

## Acknowledgments

This research was supported by the Ministry of Scientific and Technological Development and Higher Education of the Republic of Srpska under the grant no. 1251183 and the European Union’s Horizon 2020 research and innovation programme under grant agreement No 101007417, having benefited from the access provided by Directorate General Joint Research Centre in Directorate F - Health and Food - Technologies for Health (F.2) within the framework of the NFFA-Europe Pilot Transnational Access Activity, proposal [ID448]. Maximilian Krack was funded by the Fonds Wetenschappelijk Onderzoek (FWO, 1SH1C24N) as well as the supporting bench fee provided by the Bijzonder Onderzoeksfonds (BOF, BOF23INCENT17).

## Declaration of Generative AI Use

During the preparation of this manuscript, the authors used Claude Opus 5.5 (Anthropic; model version claude-opus-5-5, accessed November 2026) to improve the language and clarity of the abstract and conclusions, to suggest wording for selected sentences in the discussion, to format bibliographic references, and to check the reference list for duplicates and formatting consistency.

The tool was used to improve readability and reduce editorial errors. All AI-assisted text was critically reviewed and revised by the authors, who take full responsibility for the content and accuracy of the manuscript.